\documentclass[journal=jceda8,manuscript=article,hyperref=true]{achemso}
\usepackage{fontspec,booktabs,fancyhdr,xurl}
\setkeys{acs}{doi=true}
\hypersetup{hidelinks,breaklinks=true,
  pdftitle={Symmetry Lab for Teaching Group Theory in Molecular and Solid-State Chemistry},
  pdfauthor={Mengyue Han, Jiachen Qian, Yanling Wu, and Jun Li}}
\newcommand{\doi}[1]{\href{https://doi.org/#1}{\nolinkurl{#1}}}

\title{Symmetry Lab for Teaching Group Theory in Molecular and Solid-State Chemistry}
\author{Mengyue Han}
\author{Jiachen Qian}
\author{Yanling Wu}
\author{Jun Li}
\email{ljcj007@ysu.edu.cn}
\affiliation{State Key Laboratory of Metastable Materials Science and Technology, Hebei Key Laboratory of Microstructural Material Physics, School of Science, Yanshan University, Qinhuangdao, 066004, People’s Republic of China.}

\newcommand{\mailaddress}[1]{\href{mailto:#1}{\nolinkurl{#1}}}
\renewcommand{\emailfont}{\let\url\mailaddress}

\AtBeginDocument{\setstretch{1.18}}
\SectionNumbersOn
\newcommand{\point}[1]{\par\medskip\noindent\textbf{#1}\enspace}
\newcommand{\alttext}[1]{\par\smallskip
  {\footnotesize\raggedright\noindent\textbf{Alt text.} #1\par}}

\newcommand{\demo}[2]{\href{https://ljcj007.github.io/symmetry-lab/en/\#classroom/foundations?module=demos\&experiment=#1}{#2}}
\newcommand{\panel}[5]{%
  \makebox[0pt][l]{\hspace{#2\linewidth}\raisebox{#3\linewidth}[0pt][0pt]{%
    \demo{#1}{\XeTeXLinkBox{\phantom{\rule{#4\linewidth}{#5\linewidth}}}}}}}

\begin{document}
\thispagestyle{fancy}
\pdfbookmark[1]{Abstract}{abstract}

\begin{abstract}
\setstretch{1.10}
Teaching group theory in chemistry often requires switching between a molecular animation, a character table, and a program for calculating observables. Differences in axis conventions and column order can hide the connection between a motion and its symmetry label. Symmetry Lab brings interactive lessons, searchable symmetry data, and browser-based calculations together in English and Chinese for teaching and research. Students can follow a basis function through the operations in two tables, predict which components of a response must vanish, and test the prediction by changing one input. The reference tools cover the 32 crystallographic point groups, 230 space-group types, 122 magnetic point groups, and 1651 magnetic space-group types. Users can identify the symmetry of a crystal structure, decompose a representation, and derive constraints on property tensors. Three demonstrations illustrate the approach through projection on a triangle, polarized Raman scattering in water, and orbital occupation in a Jahn--Teller model. Further applications include diffraction, magnetic order, lattice vibrations, and band representations. In a required course enrolling 97 first-year graduate students in physics, instructors used the introductory lessons for demonstrations and independent study. Instructors reported that students found point-group operations and characters easier to follow with the animations in Symmetry Lab. 
\end{abstract}

\clearpage
\setstretch{1.06}
\setlength{\parindent}{1em}
\setlength{\parskip}{3pt plus .5pt}

\section{Introduction}

An instructor explaining a Raman spectrum may need a molecular animation from one website, a character table from another, and a separate program to predict which vibrations are active.
Even a correct calculation can appear to contradict a table if the two sources order the symmetry operations differently.
A similar problem arises in research when the axes used in a phonon calculation differ from the crystal orientation in the experiment.\cite{deLaFlor2024}

Students must connect a motion in a drawing to a matrix and then to a row of characters.\cite{Manae2016,Ainsworth2006DeFT,Rau2015}
Crandell and Pazicni found that some students chose different reflection planes for different orientations of the same molecule.\cite{Crandell2024}
In crystallography, changing the basis can alter the matrix of a symmetry operation, and shifting the origin can alter its translation part.\cite{Nespolo2018}

Physical models and interactive viewers illustrate molecular\cite{Cass2005Overview,Zeng2024VMD,Rattanapirun2023} and crystal symmetry.\cite{Casas2015CrystalModels,Johnston2026JmolCrystallography}
Teaching resources support character-table construction,\cite{Niece2012,Ho2020} representation reduction,\cite{Vibran2020} and vibrational spectroscopy.\cite{SymmSpec2025,Maya2026Genially}
The Bilbao Crystallographic Server combines reference data with programs for point-group and space-group representations.\cite{Aroyo2006}
An instructor using several such resources must still show how to test whether two labels describe the same physical motion.

Symmetry Lab connects three tasks in one bilingual website.\cite{SymmetryLabEN,SymmetryLabZH}
Students can watch a symmetry operation, look up its action on a basis function, and calculate a consequence for an observable.
The point-group atlas pairs Schoenflies and Hermann--Mauguin symbols.
For each group it relates the Mulliken labels used in chemistry to zone-center representations in a specified crystallographic setting.
A student can check a correspondence by following the signs of a single function under the same operations in both tables.

The following sections describe the website and its use in a graduate group theory course. A classroom feedback and assessment section presents the instructors' observations and a questionnaire and test designed for a subsequent follow-up.

\section{Connecting Lessons, Symmetry Data, and Calculations}

\point{Starting with a motion.}
Instructors vary in the time they devote to individual symmetry topics.\cite{Shi2026DifferentSymmetry}
Short demonstrations can be paired with worked derivations.
An instructor can pause the display, ask for a prediction, and change one setting to test it.\cite{Kearney2004POE,Bisra2018,Case2024}
For water, students use the signs of a displacement under reflection to predict a Raman channel and explain the selection rule.\cite{Biggs1996}

\point{Reading two character tables.}
Searching for $C_{2v}$ or $\mathrm{mm}2$ opens the same atlas entry.
Table~\ref{tab:convention} compares the water lesson with the atlas.
Both use $z$ as the twofold axis, but a subscript on a mirror in the atlas denotes its normal.

\begin{table}[H]
\caption{Characters of $C_{2v}$ in the Water Lesson and the Crystallographic Atlas}
\label{tab:convention}
\centering
\setlength{\tabcolsep}{3pt}
\newcommand{\posone}{\phantom{-}1} 
\renewcommand{\arraystretch}{1.15}
\small
\begin{tabular*}{\linewidth}{@{\extracolsep{\fill}}ccccc@{}}
\toprule
Mulliken & Example & Water lesson & Atlas & BC label\\
label & function & $E,\ C_2(z),\ \sigma(xz),\ \sigma(yz)$ & $E,\ m_x,\ m_y,\ C_{2z}$ & at $\Gamma$\\
\midrule
$A_1$ & $z^2$ & $(1,\posone,\posone,\posone)$ & $(1,\posone,\posone,\posone)$ & $\Gamma_1$\\
$A_2$ & $xy$  & $(1,\posone,-1,-1)$ & $(1,-1,-1,\posone)$ & $\Gamma_3$\\
$B_1$ & $xz$  & $(1,-1,\posone,-1)$ & $(1,-1,\posone,-1)$ & $\Gamma_2$\\
$B_2$ & $yz$  & $(1,-1,-1,\posone)$ & $(1,\posone,-1,-1)$ & $\Gamma_4$\\
\bottomrule
\end{tabular*}\par
\smallskip\footnotesize\raggedright
The twofold axis is $z$. The mirrors $m_x$ and $m_y$ are $\sigma(yz)$ and $\sigma(xz)$, respectively.
Bradley--Cracknell (BC) labels refer to the zone center of $P\mathrm{mm}2$ (No.~25) in the atlas setting.\cite{Liu2021,SymmetryLabEN}
\end{table}

The sequence $(1,1,-1,-1)$ appears beside $A_2$ in the lesson and $B_2$ in the atlas.
To test the assignment, follow $xy$. Both mirrors reverse its sign, and $C_2(z)$ preserves it.
Reading the atlas columns in the order $1,4,3,2$ recovers the $A_2$ row of the lesson.
This permutation aligns all four rows.

The magnetic space-group catalogue supports a related comparison between the Belov--Neronova--Smirnova (BNS) and Opechowski--Guccione (OG) numbering systems.
BNS 3.4 and OG 3.4.11 retrieve the same record.\cite{Liu2023,IUCrMag2024}

\point{Calculating with a structure.}
The calculation center loads Python libraries in the browser as needed.
A researcher can import a fully ordered crystal structure from a crystallographic information file (CIF) or a POSCAR file and compare the assigned space group with the catalogue.
Other tools return irreducible representations at a specified wave vector and the independent components of a property tensor.
A reproducible comparison specifies the structure, axes, and tolerance.

\point{Adapting a lesson.}
The student handout asks for a prediction, a controlled change, and an explanation.
The instructor guide provides worked answers and an eight-point rubric for the argument.
The bilingual index groups the article resources together. B03 opens the triangle problem, and T50 extends it to four ligand sites.

\clearpage
\section{Three Classroom Demonstrations}

\begin{figure}[H]
\centering
\begin{minipage}{.952\linewidth}
\panel{projection}{.004}{.381}{.482}{.380}%
\panel{water}{.505}{.381}{.490}{.380}%
\panel{jt}{.004}{.006}{.991}{.358}%
\includegraphics[width=\linewidth]{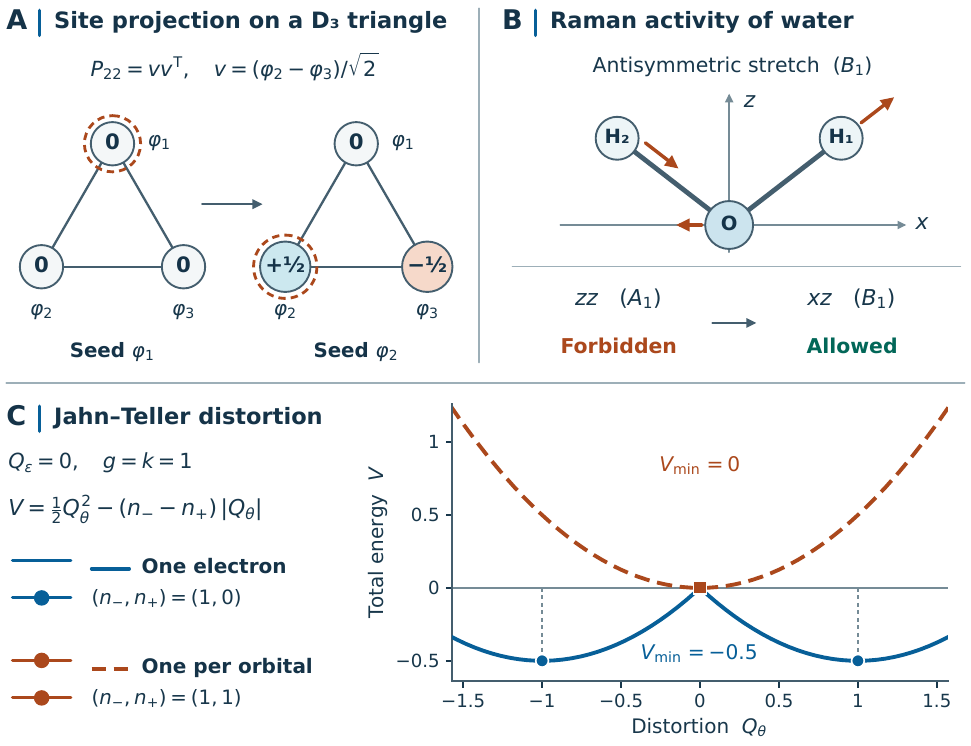}
\end{minipage}
\caption{Three comparisons drawn from Symmetry Lab calculations.\cite{RouteTriangle,RouteWater,RouteJT}
(A) Rings mark the starting site. Numbers are unnormalized projection coefficients.
(B) Arrows show displacement directions in the $xz$ plane.
(C) Dots indicate lower and upper orbital occupations $n_-$ and $n_+$. Markers locate minima along $Q_\epsilon=0$ for linear $E\otimes e$ coupling in reduced units.}
\label{fig:demos}
\alttext{Site 2 gives opposite coefficients on sites 2 and 3. The stretch is allowed in the crossed channel. Equal occupations give one energy minimum at zero distortion.}
\end{figure}

Each panel in Figure~\ref{fig:demos} links to an activity. The codes below identify it in the index.

\noindent\textbf{A. Triangle (B03).} The projector $P_{22}$ selects the partner $v$ of the $E$ doublet.
Since $\langle v|\varphi_1\rangle=0$, the first site gives zero. The second gives $v/\sqrt{2}$, revealing the component missed at site 1.\cite{Lemus2015}

\noindent\textbf{B. Water (B01).} From the $A_1$ ground state, the $xz$ polarizability component can excite the $B_1$ antisymmetric stretch. The $zz$ component cannot.\cite{SymmSpec2025,WaterNIST}

\noindent\textbf{C. Jahn--Teller coupling (B05).} One electron in the lower orbital favors distortion. With one in each orbital, the linear shifts cancel and the elastic energy favors zero distortion.\cite{Bersuker2006,Johansson2013}

\clearpage
\section{From a Motion to a Character}

How can students determine the symmetry of the vibration in Figure~\ref{fig:demos}B?
In the matrices and characters activity (B02), the images of three Cartesian unit vectors form the columns of a matrix $D$.
The character $\chi$ is the sum of the three diagonal entries.\cite{Dresselhaus2008}

\begin{figure}[H]
\centering
\includegraphics[width=.90\linewidth]{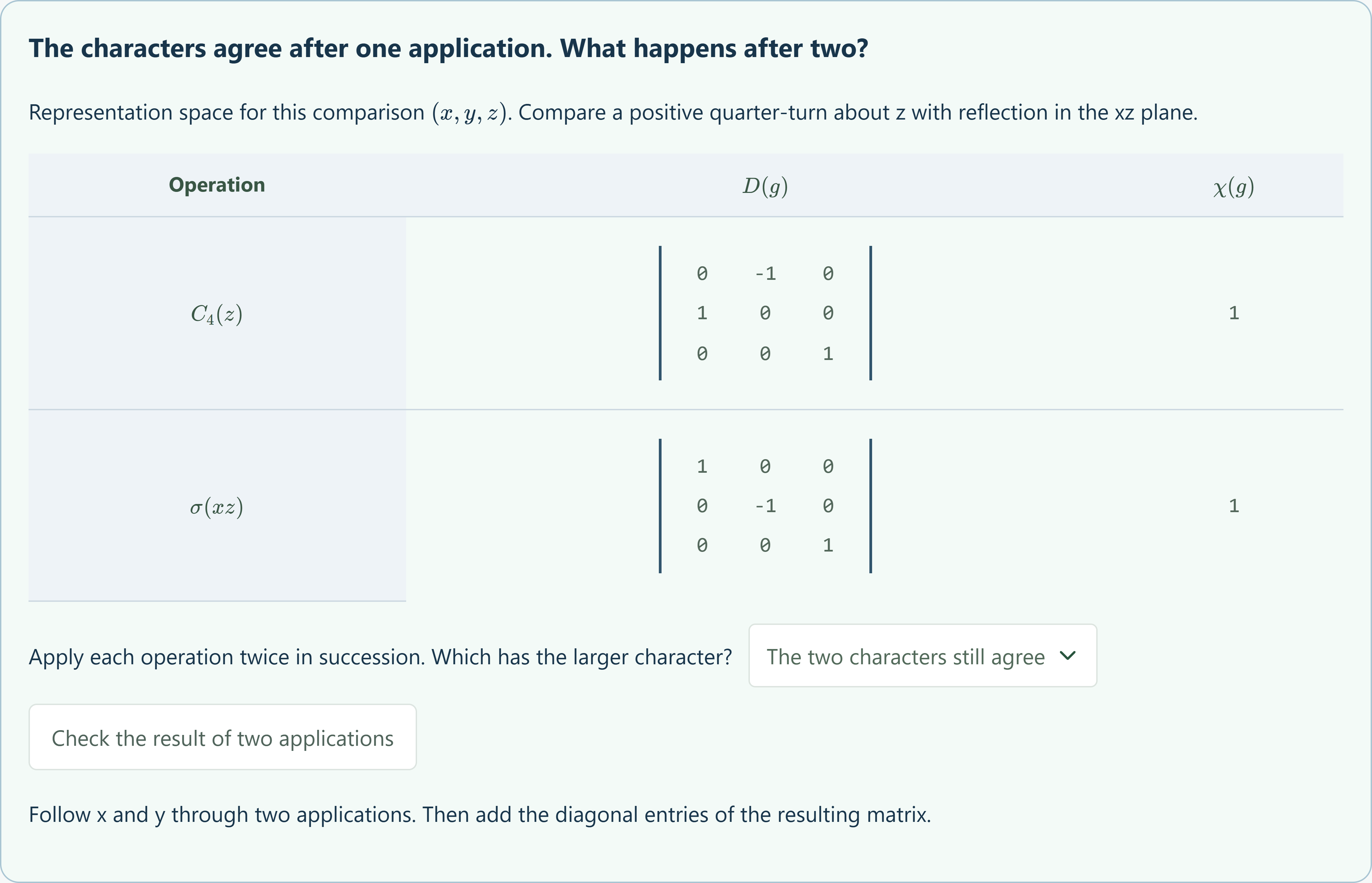}
\caption{A quarter-turn and a reflection have the same trace in the Cartesian vector representation. The selected response reveals a hint about composition. Screenshot from the authors' Symmetry Lab activity.\cite{SymmetryLabEN}}
\label{fig:hint}
\alttext{The rotation sends the first two basis vectors to different axes. The reflection reverses one arrow in place. The hint asks what happens on the second application.}
\end{figure}

For a quarter-turn about $z$, the diagonal entries are $0,0,1$.
Counting unchanged arrows happens to give the correct trace of one.
Reflection in the $xz$ plane leaves two arrows fixed, yet the trace is again one because the reversed $y$ arrow contributes $-1$.
The hint in Figure~\ref{fig:hint} suggests repeating each operation.\cite{Hattie2007}

Two quarter-turns reverse $x$ and $y$, giving $\chi(C_4^2)=-1$.
Two reflections restore all three vectors, giving $\chi(\sigma^2)=3$.
Thus the trace of $D^2$ can differ from the square of the trace of $D$.

For water, $C_2(z)$ exchanges the two hydrogen atoms, moving their displacement blocks off the diagonal of the nine-dimensional matrix.
Only oxygen contributes to the trace, giving $-1$.
Subtracting translations and rotations gives the vibrational characters $(3,1,3,1)$ in the lesson order of Table~\ref{tab:convention}.
Taking the inner product with each row yields $2A_1+B_1$.
The antisymmetric stretch reverses sign when the hydrogens exchange, identifying it as the $B_1$ mode.

\clearpage
\section{From a Selection Rule to a Raman Intensity}

The water example tests whether symmetry permits a Raman channel.
Even an allowed tensor can give zero intensity in a particular geometry.
The gallium arsenide (GaAs) activity asks students to identify which change in the measurement restores the signal.

\begin{figure}[H]
\centering
\includegraphics[width=.95\linewidth]{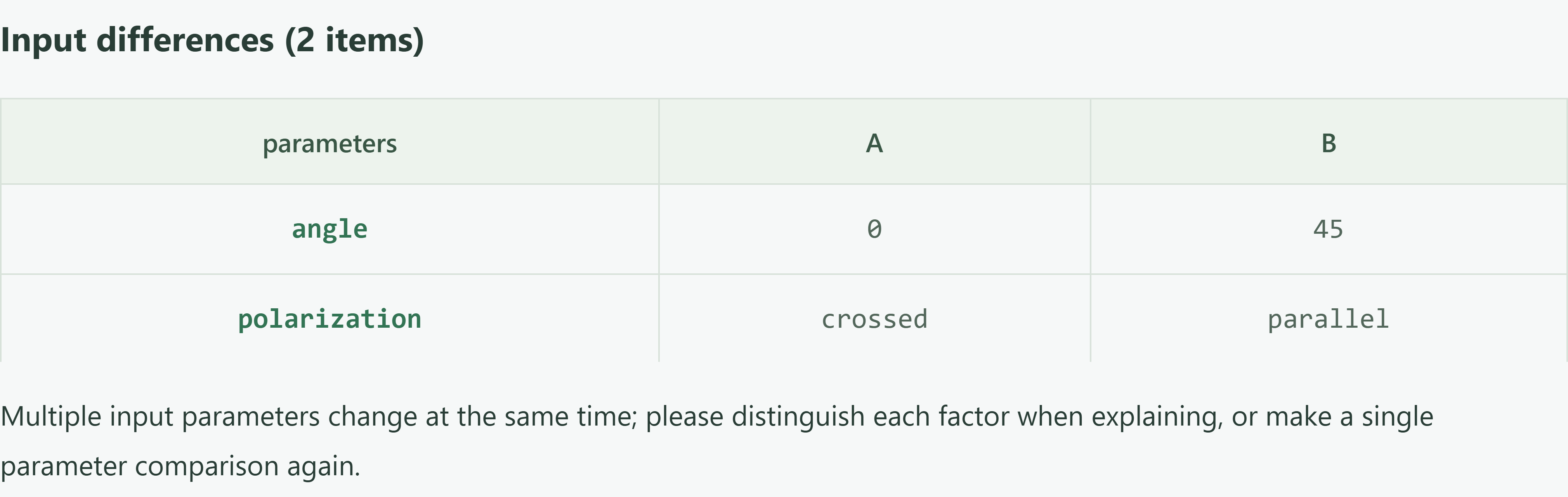}
\caption{Two GaAs Raman calculations with equal normalized intensities differ in both the angle of the incident polarization and the analyzer setting. Screenshot from the authors' Symmetry Lab comparison tool.\cite{SymmetryLabEN}}
\label{fig:control}
\alttext{Columns A and B show the angle changing from 0 to 45 degrees while the analyzer changes from crossed to parallel. The tool flags both rows.}
\end{figure}

\point{Comparing two calculations.}
In the zone-center phonon tool (T31), sum the Raman intensities of the three optical modes of zinc-blende GaAs.
Save crossed polarizations at $0^\circ$ as A and parallel polarizations at $45^\circ$ as B.
Both settings give a normalized intensity of one.
The comparison view (N11) flags two changes in Figure~\ref{fig:control}.
These runs cannot isolate the effect of the analyzer.

\point{Isolating the analyzer.}
Let $\alpha$ be the incident polarization angle from $x$ in the $(001)$ plane.
In this model only the $xy$ Raman tensor contributes for in-plane polarizations.
It maps $(\cos\alpha,\sin\alpha)$ to $(\sin\alpha,\cos\alpha)$ in normalized units.
Squaring the projections parallel and perpendicular to the incident polarization gives eqs~\ref{eq:parallel} and~\ref{eq:crossed}.
\begin{equation}
 I_{\parallel}=\sin^2(2\alpha)
 \label{eq:parallel}
\end{equation}
\begin{equation}
 I_{\perp}=\cos^2(2\alpha)
 \label{eq:crossed}
\end{equation}
Restore A and change only the analyzer to parallel.
The signal vanishes. Repeat the switch at $22.5^\circ$ and both channels give $1/2$.
A measurement at this angle alone would miss the polarization dependence.

\point{Changing coordinates.}
Rotating the basis about $z$ by $45^\circ$ in B02 changes the first two diagonal entries of the $xz$ reflection from $1,-1$ to $0,0$ and preserves its trace.
Likewise, changing coordinates preserves a Raman intensity when the tensor and both polarization vectors transform together.

\clearpage
\section{Extending a Demonstration to Materials}

\point{Diffraction.}
A missing diffraction spot presents a similar problem.
In the rock-salt model, equal scattering factors extinguish both $(100)$ and $(111)$.
Changing one factor at fixed positions restores only $(111)$.
Face centering requires the $(100)$ amplitude to vanish for either choice of weights.\cite{IUCrIntegral}
The instructor guide offers a way to elicit a student's proposed comparison before revealing the calculation.

\point{Magnetic order and lattice vibrations.}
In the ideal nickel oxide model, a translation preserves the atomic arrangement but reverses the moments on the magnetic sublattices.\cite{Shinohara2024}
A related question for lattice vibrations is how a probe distinguishes two motions of the same crystal.
The Phonopy importer reconstructs a vibration from eigenvectors, masses, and a reference structure.\cite{Togo2023}
A scattering project then varies temperature at fixed momentum transfer.
At zero temperature the annihilation term for a positive-frequency phonon vanishes, while the creation term can remain nonzero.\cite{Fair2022}

\point{Choosing a route through the website.}
The bilingual index connects 197 lessons in seven learning paths with 41 interactive activities, 74 tools, 113 materials and models, and 26 projects.
A course on electronic structure can follow an orbital from a site to a spin-free band representation.
A course on angular momentum can compare different coupling orders for the same state.
The notebook stores compatible calculations for comparison and export.

\section{Classroom Use and Assessment}

At Yanshan University, 97 first-year physics graduate students enrolled in the required \emph{Group Theory} course. Instructors used Symmetry Lab to demonstrate symmetry operations, representations, and other group theory topics, and students revisited the lessons independently. By following an operation and seeing its effect on a basis, students could connect a geometric motion with the corresponding matrix and character. The instructors reported that students found point-group operations and characters more intuitive and easier to understand with the website than with slides or board work. This feedback describes students' perceived understanding as reported by the instructors.

To investigate these experiences and students' reasoning in more detail, we designed a voluntary follow-up questionnaire and a 20-point test. The questionnaire asks how students used the website, how clearly they understood successive steps from symmetry operations to selection rules, and how the demonstrations compared with slides and board work. Open-ended questions invite students to identify a helpful or confusing step. The test combines eight multiple-choice items with three written problems on operations, character calculations, and applications. For example, students explain why a reflection that fixes two Cartesian basis vectors has character one, then use symmetry to reason about a water vibration and its allowed infrared polarization.

\section{Conclusions}

Symmetry Lab brings learning materials, symmetry reference data, and interactive calculations into one bilingual resource for group theory teaching and research. Its design addresses a recurring challenge in symmetry education: students must connect the action they see with the mathematical description they read and the physical consequences they calculate. By placing these activities together, the website makes those connections available for exploration in a common setting.

The teaching sequence invites students to predict an outcome, change a condition, and explain what the result reveals about symmetry. The classroom demonstrations show how this approach can support understanding of representations, molecular vibrations, and symmetry breaking. The wider collection extends the same approach to crystal symmetry, spectroscopy, magnetic order, and other applications. Searchable group data and calculation tools also help users carry reasoning from an introductory lesson to a new molecular or materials problem.

The reported classroom experience suggests that the visual demonstrations help students make sense of point-group operations and characters. The accompanying teaching materials and planned assessment provide a basis for adapting the website to other courses and examining students' reasoning. Together, the lessons, data, and tools offer instructors and learners a shared environment in which group theory can be studied, applied, and revisited across chemistry and condensed-matter science.

\begin{suppinfo}
\noindent\textbf{Supporting Information}\par
\small
\noindent Student handout with three investigations, seven extensions, and a project worksheet (PDF)\par
\noindent Instructor guide with worked answers, project prompts, and an assessment rubric (PDF)\par
\noindent Bilingual teaching index and calculated data for Figure~\ref{fig:demos} and the worksheets (ZIP)

\noindent\textbf{Software and data availability.}
Both language editions run in a browser.\cite{SymmetryLabEN,SymmetryLabZH}
The source archive records the version used here and the provenance of the symmetry data.\cite{SymmetryLabCode}
The browser implementation draws on SpaceGroupIrep, MSGCorep, MagneticTB, CrystKit, and CARAT.\cite{Liu2021,Liu2023,Zhang2022,CrystKit,CaratPaper,Carat}
After extraction, open \texttt{index.html} to search offline. Links to the website require Internet access.

\end{suppinfo}


\singlespacing
\renewcommand{\bibfont}{\fontsize{10}{12}\selectfont\raggedright\interlinepenalty=10000}
\setlength{\bibsep}{1.75pt}
\bibliography{references}
\end{document}